\documentclass[aps,prapplied,reprint,superscriptaddress]{revtex4-2}

\usepackage{amsmath}          
\usepackage{amssymb}          
\usepackage{amsfonts}         
\usepackage{mathtools}        
\usepackage{bm}               
\usepackage{upgreek}     
\usepackage{graphicx}
\usepackage{float}
\usepackage[dvipsnames]{xcolor}

\usepackage[
    compatibility=false,
    font=small,
    labelfont=bf
]{caption}

\usepackage{subcaption}

\usepackage[dvipsnames]{xcolor} 
\usepackage{tikz}             
\usetikzlibrary{arrows.meta,positioning,decorations.pathmorphing,calc}
\usepackage{pgfplots}         
\pgfplotsset{compat=1.18}
\usepackage{circuitikz}       

\usepackage{booktabs}         
\usepackage{multirow}         
\usepackage{dcolumn}          

\usepackage{hyperref}         
\hypersetup{
  colorlinks=true,
  linkcolor=blue,
  citecolor=blue,
  urlcolor=blue,
}
\usepackage[noabbrev,capitalise]{cleveref} 

\usepackage{float}            
\usepackage{enumitem}         
\usepackage{natbib}           
\usepackage{listings}         
\usepackage{algorithm}        
\usepackage{algpseudocode}    

\begin{document}

\preprint{APS/PRApplied}

\title{Degenerate Parametric Amplification in a Superconducting Millimeter-Wave Nanowire Resonator}

\author{Mohammad Farhan Rawnak}
\affiliation{Stanford University, Stanford, California 94305, USA}
\affiliation{SLAC National Accelerator Laboratory, Menlo Park, California 94025, USA}

\author{Debadri Das}
\affiliation{Stanford University, Stanford, California 94305, USA}
\affiliation{SLAC National Accelerator Laboratory, Menlo Park, California 94025, USA}

\author{Kevin Multani}
\affiliation{Stanford University, Stanford, California 94305, USA}

\author{Amir H. Safavi-Naeini}
\affiliation{Stanford University, Stanford, California 94305, USA}

\author{Emilio Nanni}
\affiliation{SLAC National Accelerator Laboratory, Menlo Park, California 94025, USA}

\begin{abstract}
Low-noise parametric amplification at millimeter-wave (mm-wave) frequencies is an important capability for extending superconducting quantum measurements and ultrasensitive detection beyond the conventional microwave regime. Here, we demonstrate a resonant nanowire kinetic-inductance parametric amplifier (NKIPA) operating near $91~\mathrm{GHz}$ at a device temperature of $1.2~\mathrm{K}$. The amplifier is realized using a lumped-element NbTiN resonator coupled to a WR-10 waveguide through a tapered slotline transition. From the power-dependent resonance shift, we extract a Kerr nonlinearity of $K/2\pi  \approx -2~\mathrm{kHz/photon}$. Using two pump tones symmetrically placed about the resonator operating frequency, we activate four-wave mixing and obtain phase-insensitive gain approaching $18~\mathrm{dB}$ with an average gain–bandwidth product of $37~\mathrm{MHz}$. The amplifier exhibits a $1$-dB compression power of  $P_{1\mathrm{dB}}\approx -77~\mathrm{dBm}$ at the device input, with an uncertainty set by the input-line attenuation calibration. In the degenerate configuration, we additionally observe phase-sensitive amplification and deamplification arising from coherent interference between the signal and idler fields. These results establish kinetic-inductance nonlinearity as a practical route to resonant parametric amplification in the W-band and provide a pathway toward low-noise mm-wave amplification for high-frequency superconducting-qubit readout, quantum interconnect via mm-wave, and dark-matter detection.
\end{abstract}

\maketitle

\section{Introduction}
\label{sec:intro}

Superconducting qubits have advanced significantly over the past two decades, emerging as a leading platform in the pursuit of scalable quantum computing \cite{nakamura1999coherent,ai2024quantum}. Traditionally, these systems operate in the microwave regime (4-8 GHz) where a primary challenge is the stringent cooling requirement,specifically, the reliance on dilution refrigerators to maintain millikelvin (mK) base temperatures with limited cooling power for large-scale quantum systems. Although progress has been made in deploying larger systems with increased cooling capacity at mK temperatures \cite{krinner2019engineering,hollister2022large,guan2025development}, there is growing interest in exploring circuit quantum electrodynamics (cQED) at mm-wave frequencies (30-300 GHz) \cite{anferov2020millimeter,Anferov_2024}. At such high frequencies, Bose-Einstein statistics for thermal photons indicate that operating temperatures can be elevated above 1~K while still preserving quantum behavior. This temperature regime is readily accessible using standard cryocoolers, significantly relaxing thermal constraints. Furthermore, increasing the operating frequency reduces the footprint of on-chip components, a critical advantage for system scalability.

It has been demonstrated recently  \cite{kurilovich2025high} that state-of-the-art quantum non-demolition (QND) \cite{braginsky1996quantum} readout fidelities can be achieved by strongly coupling a low-frequency transmon qubit to a far blue-detuned readout resonator. Increasing the ratio of readout-to-qubit frequencies exponentially suppresses population “leakage” out of computational subspace caused by measurement-induced state transitions (MIST)\cite{sank2016measurement}, thereby improving overall readout fidelity \cite{connolly2025full}. In the original work, the design frequency of the transmon was limited by the available quantum-limited amplifier, operating at $\sim 9$ GHz. To scale this approach to standard 8 GHz transmon qubits, the readout resonator must be placed near 100 GHz to maintain the necessary suppression factor. However, in the absence of parametric amplifiers in this frequency range, readout fidelity would be limited by the noise added by a high-electron-mobility transistor (HEMT) amplifier. Although progress has been made in developing near quantum-limited Josephson parametric amplifiers (JPAs) in the sub-30 GHz regime \cite{hao2026wireless,wang2026k}, these devices do not allow the operating temperature to be elevated beyond a few hundred millikelvin. To reach the desired 1 K operation, one has to operate at $\sim100$ GHz. Parametric conversion at 95 GHz has been previously observed \cite{anferov2020millimeter} but these devices were not optimized to operate as a standalone amplifier and had limited operating bandwidth. In order to perform high fidelity QND readout of qubits at mm-wave frequencies, we need to develop quantum-limited parametric amplifiers in the mm-wave band.
\begin{figure*}[t]
    {\centering
    \includegraphics[width=\textwidth]{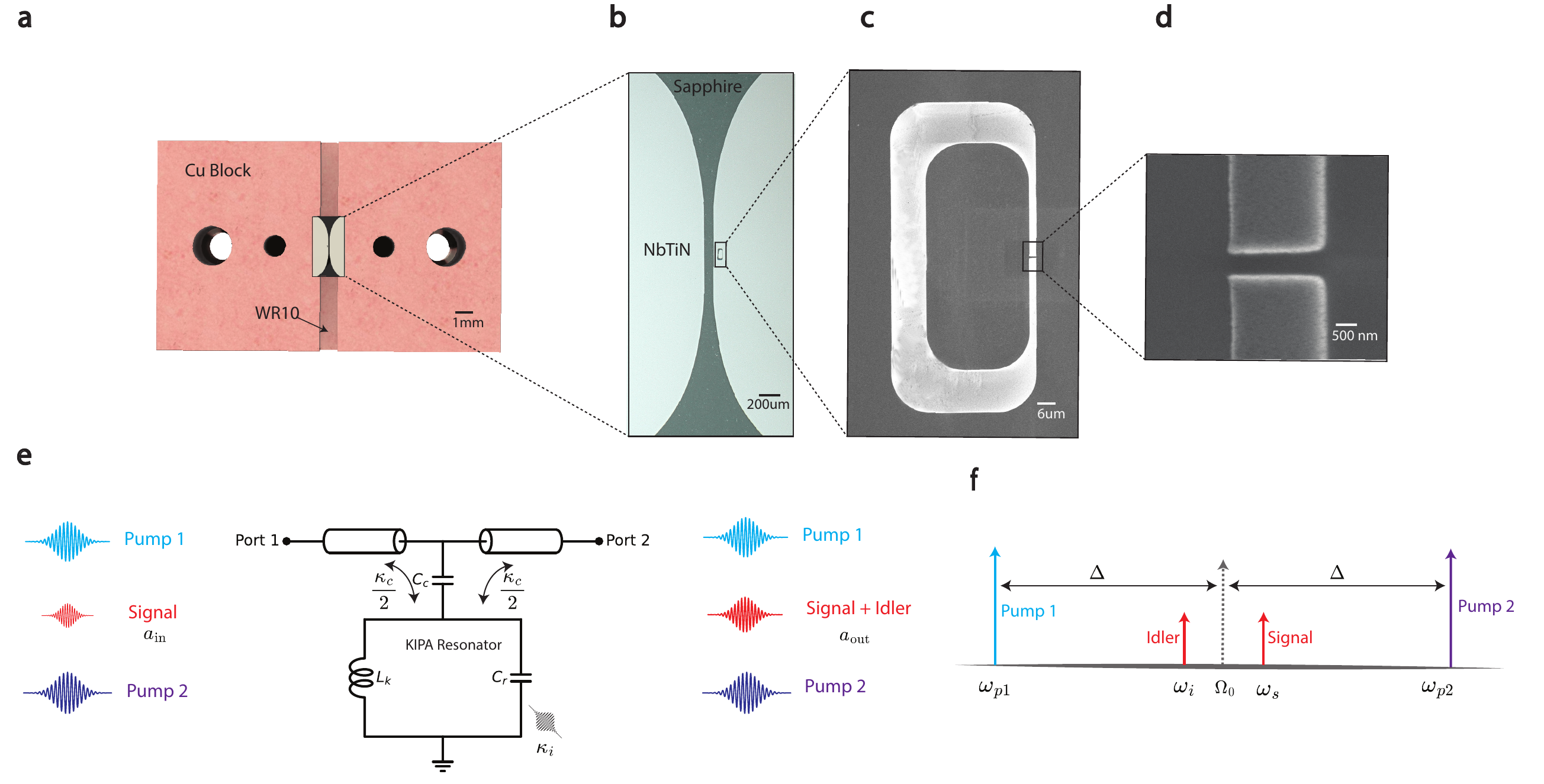}
    \par}
 \caption{\textbf{Millimeter-wave NKIPA with two symmetric pump tones.} (a) CAD rendering of the copper WR-10 waveguide package, showing the sapphire chip mounted in the lower half. (b) Close-up view of the assembled chip inside the copper package. (c) Electron micrograph of the resonator region, showing a lumped-element resonator consisting of a large capacitor pad (dark gray area) connected to the ground plane by an NbTiN nanowire (boxed region, magnified in (d)). (d) Magnified electron micrograph of the nanowire. (e) Simplified hanger-resonator circuit model of the NKIPA. (f) Schematic of the two-pump amplification scheme. Two pump tones, $\omega_{p1}$ and $\omega_{p2}$, are placed symmetrically about the effective center frequency $\Omega_0$. A signal at $\omega_s$ is amplified and generates an idler at $\omega_i=\omega_{p1}+\omega_{p2}-\omega_s$.}
\label{fig:device_schematic}
\end{figure*}

Beyond qubit readout, low-noise mm-wave amplification could also benefit quantum interconnects and hybrid quantum systems. Millimeter-wave photons have been proposed as a means of connecting superconducting quantum processors \cite{Pechal2017}, while multistage quantum transduction schemes employing intermediate-frequency modes offer a potential route for interfacing microwave quantum systems with optical networks \cite{Sahbaz2024,Wang2023}.Such interfaces could enable the integration of superconducting circuits with distinct quantum platforms \cite{Clerk2020}.These applications further motivate the development of low-noise, phase-sensitive parametric amplifiers operating at mm-wave frequencies.

Moreover, W-band (75-110 GHz) axion haloscopes such as CADEx target axion-photon conversion signals near 90 GHz \cite{Aja2022CADEx}, further motivating the development of quantum-limited parametric amplifiers in this band, serving as the first stage of amplification within a receiver chain. Parametric amplifiers have already been developed and implemented for lower-frequency axion haloscopes \cite{Kutlu2021JPA,DiVora2023TWPA}, while proposed dielectric and plasma haloscopes similarly emphasize the importance of
low-noise first-stage amplification
\cite{Beurthey2020MADMAX,ALPHA2026Design}.

In this work, we demonstrate a parametric amplifier operating at 91 GHz, leveraging the kinetic inductance nonlinearity of niobium titanium nitride (NbTiN). We report phase-insensitive amplification of approaching 18 dB at a temperature of 1.2 K. Additionally, we observe a phase-sensitive gain utilizing a dual-detuned pump scheme. This device not only paves the way for high-fidelity quantum measurements at mm-wave frequencies but also opens new avenues for applications in mm-wave astronomy and dark matter searches within this spectral band.

\section{Device Design And Fabrication}

Conventional Al--AlO$_x$--Al Josephson junctions face a fundamental
material limitation at mm-wave frequencies due to the relatively small superconducting gap of aluminum, corresponding to a pair-breaking frequency $2\Delta_0/h \approx 90~\mathrm{GHz}$~\cite{Sellem2025}. We therefore use NbTiN, a disordered superconductor with a substantially larger superconducting gap. For NbTiN films, superconducting gap of $2\Delta_0/h$ $\approx 1 \mathrm{THz}$ has been observed
\cite{Popinciuc2012}. Additionally, NbTiN has a high intrinsic Kinetic Inductance (KI) nonlinearity which arises from the inertia of current-carrying Cooper pairs storing electromagnetic energy in their collective motion rather than solely due to the magnetic field \cite{Kher2017}. The current dependence of a kinetic inductor can be modeled as \cite{PhysRevApplied.18.064088}:

\begin{equation}
L_k(I) \approx L_{k0}\left[1+\left(\frac{I}{I_*}\right)^2+\left(\frac{I}{I_*}\right)^4+...\right],
\end{equation}
where $L_{k 0}$ is the linear kinetic inductance of the material and $I_*$ is the characteristic current that determines the scale of the nonlinearity. The current dependence of the kinetic inductance has a quartic interaction in the circuit Hamiltonian, giving rise to a Kerr nonlinearity, analogous to nonlinear optics \cite{Kher2017}. This allows four-wave mixing (4WM) on applying appropriate pump tones in presence of a weak signal \cite{Eom2012Wideband,Chaudhuri2017Broadband}. In 4WM, two pump photons are converted into a signal photon and an idler photon, following energy conservation $\omega_{p1}+\omega_{p2}=\omega_s+\omega_i$. The two- pump 4WM scheme is advantageous because of the large separation between the pump and signal tones which allows the amplified signal analysis without the filtration of the pump and also suppresses  spurious nonlinear processes. \cite{Xu2023MagneticField}

We implement the parametric amplifier using a single resonator hanger-coupled  to a feedline. Our device architecture can be understood by a simplified circuit schematic in Fig.~\ref{fig:device_schematic}. It consists of a lumped-element capacitor island shunted to the ground plane by a nanowire inductor. From here on, we will refer to this resonator as the NKIPA (nanowire kinetic inductance parametric amplifier). To couple the NKIPA to a WR-10 waveguide, we design a Vivaldi-tapered \cite{Rana2018Vivaldi} slotline transition inspired from Ref.~\cite{Anferov_2024}. 
The resulting slotline mode is differential in nature: the voltage across the slot produces an electric-field coupling to the resonator capacitor, while the  currents flowing along the slot edges produce magnetic-field coupling to the resonator inductor. 

In order to reduce the required pump power for amplification via 4WM, the nonlinearity of the resonator should be maximized. One way to achieve this is by reducing the nanowire volume. Here, we lithographically produce a nanowire with lateral dimensions of 500 nm by 2~$\mu$m. Mattis-Bardeen theory gives $L_{\mathrm{k}}(0)=\hbar R_{\mathrm{n}} / \pi \Delta_0$ for a nanowire with normal state resistance $R_{\mathrm{n}}$ and superconducting gap parameter $\Delta_0$.
The device is fabricated on 14.5 nm NbTiN thin film sputtered on a 100~$\mu$m thick sapphire substrate. Sheet inductance ($L_{k0}$) and critical temperature ($T_c$) of our films was measured separately and determined to be $\sim$14 pH$/\square $
and 10 K respectively. To define the NKIPA, we perform electron beam lithography with 6\% Hydrogen silsesquioxane (HSQ) as a negative e-beam resist mask. After developing the resonator with a timed two-stage rinse process in Microposit MF319 and 2\% Tetramethylammonium hydroxide (TMAH), we define the larger features with standard aligned photolithography using SPR3612 positive photoresist to pattern the ground plane and Microposit MF26A for development. Finally, reactive ion etching (RIE) with Sulfur hexafluoride/Oxygen
(S$F_6$/$O_2$) plasma is used to etch exposed NbTiN on the chip. After the etch step, any residual contaminants of organic and inorganic nature are thoroughly removed using heated N-Methyl-2-Pyrrolidone (NMP) at $80^\circ$C, followed by a short 6:1 Buffered Oxide Etchant (BOE) rinse before immediately thermally clamping the chip to a high-purity oxygen free copper package using GE varnish, as shown in Fig.~\ref{fig:device_schematic}.

\section{Results}
\label{sec:methods}

\subsection{Resonator Characterization}
\label{subsec:Resonator Characterization}
The nonlinearity of kinetic-inductance resonators has been studied in
detail in Refs.~\cite{PhysRevApplied.18.064088,parker2022degenerate,
Xu2023MagneticField}. Using the convention adopted here, we write the
resonator Hamiltonian as

\begin{figure}[!t]
    \centering    \includegraphics[width=0.9\linewidth]{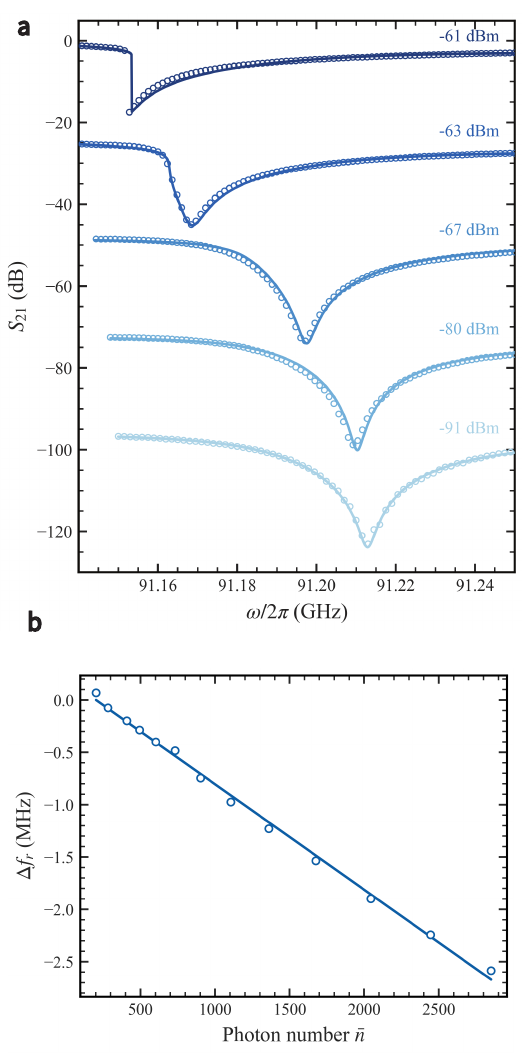}
    \caption{\textbf{Kerr nonlinearity characterization.}
    (a) Measured transmission $S_{21}$ (markers) and fits (solid lines)
    of the NKIPA at increasing input powers. The response evolves from
    an approximately linear resonance at low power to a strongly
    nonlinear resonance near the bifurcation regime. The traces are
    vertically offset by $25~\mathrm{dB}$ for clarity.
    (b) Resonance-frequency shift $\Delta f_r$ as a function of the
    estimated intracavity photon number $n_{\mathrm{ph}}$. The linear fit yields
    a Kerr coefficient of $K/2\pi\approx-2~\mathrm{kHz/photon}$}
    \label{fig:S21_fit}
\end{figure}

\begin{equation}
\frac{\hat{H}}{\hbar}
=
\omega_r\hat{a}^{\dagger}\hat{a}
+
\frac{K}{4}
\hat{a}^{\dagger 2}\hat{a}^{2},
\label{eq:kerr_hamiltonian}
\end{equation}

where $\hat{a}$ ($\hat{a}^{\dagger}$) is the bosonic annihilation
(creation) operator, $\omega_r$ is the resonator frequency, and $K$ is
the Kerr nonlinearity, defined in detail in Appendix~B. The total
photon decay rate is
$\kappa=\kappa_c+\kappa_i$, where $\kappa_c$ is the external coupling
rate and $\kappa_i$ is the internal loss rate. We drive the resonator
at frequency $\omega_d$ with input power $P_{\mathrm{in}}$.

We first characterize the resonator nonlinearity by experimentally
measuring its Kerr coefficient. For this measurement, we record the
transmission coefficient $S_{21}$ of the resonator in the hanger
configuration. Using input--output theory for a nonlinear Kerr
resonator, we model the transmission response as:
\cite{anferov2020millimeter}

\begin{equation}
S_{21}
=
1-
\frac{\kappa_c}{\kappa_c+\kappa_i}
\frac{e^{i\phi}}{\cos\phi}
\frac{1}{1+2i(\delta-\xi n)} .
\label{eq:kerr_s21}
\end{equation}

Here $\delta$, $\xi$, and $n$ are dimensionless variables that represent various resonator parameters like drive frequency, Kerr nonlinearity, and
intracavity photon population respectively, as defined in Appendix~B.

Extracting the Kerr coefficient requires an estimate of the average
intracavity photon number corresponding to each applied drive power.
We estimate the power reaching the slotline by subtracting the known
room-temperature attenuation and the calibrated insertion loss of the
WR-10 input line from the source power. The calibration gives an
estimated uncertainty of approximately $\pm3~\mathrm{dB}$ in the
power delivered to the device.

Figure~\ref{fig:S21_fit}(a) shows the measured transmission at several input powers. At the lowest power ($-91~\mathrm{dBm}$), $\xi\approx0$ and the measured dip coincides with the linear resonance, $\omega_r\approx\omega_0$. As the drive increases, the Kerr term pulls the resonance to lower frequency and the line shape becomes asymmetric, steepening on its low-frequency side ($-67$ and $-63~\mathrm{dBm}$ traces). In the normalized variables of Eq.~\eqref{eq:kerr_s21}, the steady-state occupation obeys Eq.~\eqref{eq:kerr_selfconsistent} (Appendix~\ref{app:nkipa_gain_model}). With $\xi$ defined in Eq.~\eqref{eq:normalized_kerr_variables} and $K<0$, $\xi$ is positive, and Eq.~\eqref{eq:kerr_selfconsistent} has three real solutions for $n$ over a finite range of detuning once $\xi>\xi_b=4/\sqrt{27}\approx0.77$, neglecting nonlinear loss. Above it, the middle solution is unstable, and a frequency sweep jumps between the two stable branches, as in the $-61~\mathrm{dBm}$ trace.

Each intracavity photon lowers the resonance frequency by $|K|/2$. The transmission dip of Eq.~\eqref{eq:single_tone_s21_dimensional} occurs where $\Delta_{\rm eff}=0$, so the dip shifts as $\Delta\omega_r=Kn_{\mathrm{ph}}/2$, with $K$ set by the kinetic inductance and the characteristic current $I_*$ through Eq.~\eqref{eq:K_definition}. Following the procedure of Ref.~\cite{PhysRevApplied.19.034024}, we compute $n_{\mathrm{ph}}$ at each input power from Eq.~\eqref{eq:single_tone_alpha}, using the calibrated drive power and the fitted resonator parameters (Appendix~\ref{app:nkipa_gain_model}), and fit $\Delta\omega_r$ against $n_{\mathrm{ph}}$ with a straight line whose slope is $K/2$.

Figure~\ref{fig:S21_fit}(b) shows the measured resonance-frequency shift as a function of the estimated intracavity photon number. For this NKIPA, we obtain a Kerr nonlinearity of approximately $K/2\pi\simeq-2~\mathrm{kHz/photon}$. The uncertainty in the calibrated drive power propagates directly into the inferred photon number and therefore into the extracted Kerr coefficient, giving an estimated
range of $|K|/2\pi\simeq1$--$3~\mathrm{kHz/photon}$.

\subsection{Degenerate Parametric Amplification}
\label{subsec:two_pump_gain}

A kinetic-inductance resonator can operate as a Kerr parametric
amplifier when a sufficiently strong drive activates four-wave mixing
(4WM) through the current-dependent kinetic inductance. Parametric
amplifiers are commonly distinguished by whether the signal and idler
occupy the same resonant mode or two distinct modes
~\cite{WinkelPhysRevApplied.13.024015}. In our device, both the signal
at $\omega_s$ and the idler at $\omega_i$ lie within the same NKIPA
resonance. We therefore operate the device as a single-mode Kerr
parametric amplifier using two nondegenerate pump tones placed
symmetrically about a center frequency $\Omega_0$. The strictly
degenerate operating point occurs when the signal and idler also
coincide in frequency at $\Omega_0$.

\begin{figure*}[!t]
    \centering
    \includegraphics[width=\textwidth]{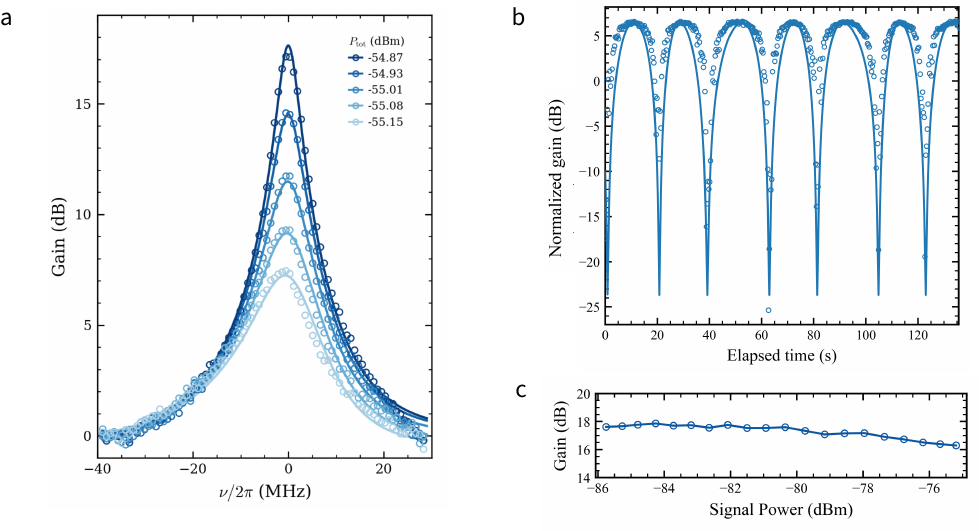}
    \caption{\textbf{Amplifier gain characteristics and compression.}
    (a) Phase-insensitive gain as a function of signal detuning
    $\nu=\omega-\Omega_0$ for different pump powers. Markers show the
    measured data and solid lines show fits to
    Eq.~\eqref{eq:signal_gain}.
    (b) Phase-sensitive gain at the degenerate operating point, measured in the
time domain with the probe held fixed and the pump center frequency offset
by $\delta f\approx25$~mHz. The slowly advancing probe phase relative to the
pump-defined reference produces alternating amplification and deamplification
with period $T_{\rm PSA}\approx20$~s. The gain is normalized by the
phase-insensitive gain $G_{\rm PI}$ at the same pump settings; maxima approach
the coherent signal--idler limit of $\approx6$~dB. 
    (c) Peak signal gain as a function of input signal power.}
    \label{fig:DG_gain}
\end{figure*}

We first identify the nonlinear operating region of the resonator using a high-power single-tone frequency sweep and locate the onset of bifurcation~\cite{zhao2024,thomas2022,yang2025}. We then choose
$\Omega_0$ near this operating point and apply two pump tones at
$\omega_{p1}=\Omega_0+\Delta$ and
$\omega_{p2}=\Omega_0-\Delta$, where $\Delta$ is the pump detuning from the center frequency. We choose $\Delta$ large enough to separate the strong pump tones from the signal band.

The two pumps define the 4WM center frequency $\Omega_0$; we do not apply a physical pump tone at this frequency. Energy conservation requires

\begin{equation}
    \omega_s+\omega_i
    =
    \omega_{p1}+\omega_{p2}.
\end{equation}

Thus, a signal at $\omega_s=\Omega_0+\nu$ generates an idler at
$\omega_i=\Omega_0-\nu$. We generate the two pump tones from a single mm-wave source using an IQ mixer and generate the weak probe with the VNA. We lock all room-temperature sources to a common $10~\mathrm{MHz}$ rubidium frequency reference. During each probe frequency sweep, we hold the two pump frequencies and powers fixed and measure the complex transmission of the weak probe.

To model the gain profile, we use the stiff-pump approximation and linearize the Kerr-resonator dynamics about the two-pump steady state. As derived in Appendix~B, the transmitted signal amplitude is

\begin{equation}
g_s(\nu)
=
1
-
\frac{\kappa_c}{2}
\frac{
\frac{\kappa}{2}-i\left(\Delta_c+\nu\right)
}{
\left(\frac{\kappa}{2}\right)^2
+\Delta_c^2
-\nu^2
-\left|\epsilon\right|^2
-i\kappa\nu
}.
\label{eq:signal_gain}
\end{equation}

Here, $\nu=\omega-\Omega_0$ is the probe detuning from the two-pump center frequency, and $\kappa=\kappa_c+\kappa_i$ is the total resonator linewidth, with $\kappa_c$ the external coupling rate and $\kappa_i$ the internal loss rate. We define the effective detuning relative to the pump-shifted resonance as $\Delta_c=\omega_c-\Omega_0$, where $\omega_c=\omega_r+K(n_1+n_2)$. Here, $\omega_r$ is the low-power resonator frequency, $K$ is the Kerr coefficient, and
$n_1=|B|^2$ and $n_2=|C|^2$ are the steady-state intracavity photon populations associated with the two pump tones. The two pumps generate an effective four-wave-mixing coupling

\begin{equation}
    \epsilon
    =
    K\sqrt{n_1n_2}\,e^{i\varphi_p},
    \qquad
    \varphi_p=\varphi_1+\varphi_2,
\end{equation}

where $\varphi_1$ and $\varphi_2$ are the intracavity phases of the two pump fields.For a probe with no coherent idler input, the phase-insensitive signal power gain is
$G(\nu)=|g_s(\nu)|^2$.

Fig.~\ref{fig:DG_gain}(a) shows the measured phase-insensitive gain profiles together with fits to Eq.~\eqref{eq:signal_gain}. The model
reproduces both the peak gain and the frequency dependence of the measured response.In these fits, $Q_c=1400$ is fixed from single-tone spectroscopy (Appendix~\ref{app:gain_fits}), and the inferred total on-chip pump power is approximately $-55~\mathrm{dBm}$.
The saturation power provides an important measure of the amplifier dynamic range. We characterize the saturation behavior at the operating point with the highest measured parametric gain, as shown in Fig.~\ref{fig:DG_gain}(c). We infer the probe power at the device by estimating approximately $100~\mathrm{dB}$ of total attenuation between room temperature and the NKIPA input. The gain decreases by $1~\mathrm{dB}$ at an estimated device-input signal power of approximately $-77\pm3~\mathrm{dBm}$, with the uncertainty dominated by the calibration of the probe-line attenuation.

The same two-pump configuration also supports phase-sensitive amplification
at the degenerate operating point. For a probe at $\omega_s=\Omega_0$, energy conservation places the idler at $\omega_i=2\Omega_0-\omega_s=\Omega_0$, so the signal and idler occupy the same frequency and interfere coherently at the output. Because the idler is generated with the conjugate of the probe phase,the output depends on the relative phase
$\Phi=\varphi_s-(\varphi_{p1}+\varphi_{p2})/2$, and the gain varies as $G_{\rm PSA}=G_{\max}\cos^2\Phi+G_{\min}\sin^2\Phi$
[Eq.~\eqref{eq:ideal_psa_gain}]. Here $G_{\max,\min}=(|g_s|\pm|g_i|)^2$, where $g_i$ is the idler amplitude of Eq.~\eqref{eq:gi_appendix}, are the gains of the amplified and deamplified field quadratures~\cite{RoyDevoret2016,parker2022degenerate}.

Rather than sweeping the phase of either source, we hold the probe frequency fixed and offset the pump center frequency $\Omega_0$ from the probe by $\delta f\approx25$~mHz. The phase $\Phi$ then advances as $2\pi\delta f\,t$, and the gain alternates between amplification and deamplification with period $T_{\rm PSA}=1/(2\delta f)\approx20$~s. We record the transmitted probe with the VNA in CW mode (IF bandwidth $10$~Hz). Figure~3(b) shows the measured gain normalized by the phase-insensitive gain $G_{\rm PI}\approx 18$~dB measured at the same pump settings. In this normalization, the amplification maxima are expected to reach $G_{\max}/G_{\rm PI}=(1+|g_i|/|g_s|)^2$, which approaches $4$ ($\approx6$~dB) at high gain where $|g_i|\simeq|g_s|$, consistent with the measured maxima. The deamplification minima reach approximately $-25$~dB relative to $G_{\rm PI}$, i.e., $-7$~dB relative to the pump-off transmission.

For a constant offset, $\Phi$ would increase linearly and the modulation would be strictly periodic. Although all sources share a common 10~MHz reference,
residual phase noise in the independent pump and probe synthesis chains, multiplied by their passive $\times6$ frequency multipliers, together with slow
phase drift in the non-common paths before the directional coupler, causes $\Phi(t)$ to deviate slowly from linear growth. The spacing between successive
extrema therefore varies during the measurement. We model this with a slowly varying phase correction, as described in Appendix~D.

\begin{figure}[t]
    \centering
    \includegraphics[width=\linewidth]{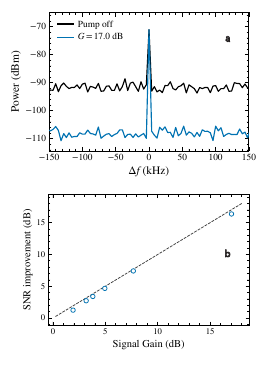}
    \caption{\textbf{Noise characterization of the NKIPA.}
 (a) Spectrum-analyzer traces (RBW \(= 300\)~Hz) measured with the pumps off (black) and with the NKIPA operated at a signal gain of \(G = 17\)~dB (blue). The pump-off trace is shifted up by 17~dB for clarity.
(b) SNR improvement,
$\Delta\mathrm{SNR}(G)=\mathrm{SNR}_{\mathrm{on}}(G)-\mathrm{SNR}_{\mathrm{off}}$,
as a function of measured signal gain. Open circles show the measured
values, and the dashed line indicates $\Delta\mathrm{SNR}=G$.
The SNR improvement reaches approximately $16\,\mathrm{dB}$ at
$17\,\mathrm{dB}$ gain, indicating that the NKIPA gain suppresses
the input-referred contribution of downstream amplifier noise.}
    \label{fig:noise}
\end{figure}

\subsection{Noise Characterization}

We characterize the noise performance of the NKIPA using a weak coherent probe near the amplifier operating frequency. Figure~\ref{fig:noise}(a) compares spectrum-analyzer traces, recorded with a resolution bandwidth of \(300~\mathrm{Hz}\), measured with the pumps off and with the NKIPA operated at a signal gain of \(G=17~\mathrm{dB}\); for clarity, the pump-off trace is shifted up by \(17~\mathrm{dB}\) so that the two traces do not overlap. When the pumps are enabled, the probe tone measured at the spectrum analyzer increases by \(G \approx 17~\mathrm{dB}\). The corresponding improvement in the signal-to-noise ratio
(SNR) is therefore approximately $16$--$17~\mathrm{dB}$, comparable to the measured parametric gain. Following Ref.~\cite{PhysRevApplied.19.034024}, we define the SNR improvement as
\(\Delta\mathrm{SNR}(G)=\mathrm{SNR}_{\mathrm{on}}(G)-\mathrm{SNR}_{\mathrm{off}}\),
where \(\mathrm{SNR}_{\mathrm{off}}\) is measured with the pumps off, that is, with the cryogenic HEMT as the first amplifier. As shown in Fig.~\ref{fig:noise}(b), the SNR improvement increases linearly with signal gain over the full measured range, closely following \(\Delta\mathrm{SNR}\simeq G\) and reaching approximately \(16~\mathrm{dB}\) at \(17~\mathrm{dB}\) gain. The NKIPA gain therefore suppresses the contributions of the cryogenic HEMT and the room-temperature low-noise amplifier in proportion to \(G\), while the noise at the NKIPA input, including quantum fluctuations and any noise added by the NKIPA, remains well below the measured system noise at all gains reached here.

The hanger geometry limits both the externally observed gain
and the noise performance. Because the resonator couples equally
to both feedline directions, half of the power emitted by the
resonator propagates back toward the source, so the transmitted
gain and the gain--bandwidth product are lower than for a
single-port amplifier with the same $\kappa_c$
(Appendix~\ref{app:gain_fits}). Vacuum fluctuations entering
through the unused feedline direction reach the output through
the $(g_s-1)$ and $g_i$ terms of
Eq.~\eqref{eq:quantum_transmitted_field} and contribute added
noise beyond that of the signal port, as also noted for
transmission-mode kinetic-inductance amplifiers~\cite{Frasca2024}.
Both geometric limitations would be removed by single-sided
coupling, which, together with a larger $\kappa_c$ at fixed
Kerr nonlinearity, could provide sufficient externally observed
gain for the NKIPA input noise to dominate the system noise.
The larger linewidth would require a correspondingly stronger
pump drive.

Furthermore, a direct determination of the NKIPA added noise requires an independently calibrated input-noise source, which is challenging to implement at W-band frequencies. A variable-temperature noise source could, in principle, provide an absolute calibration. Stainless-steel WR-10 waveguide reduces the thermal link between the source and the mixing-chamber stage; nevertheless, at W-band frequencies the source must be heated to several kelvin to generate an appreciable thermal photon population. Maintaining this temperature gradient without heating the NKIPA therefore remains technically challenging.
Shot-noise tunnel junctions offer another possible calibration method, but broadband impedance matching and integration of a calibrated junction with a W-band waveguide circuit have not yet been established for our measurement architecture. A transmon–cavity system could also be used to infer the cavity noise occupation. At W-band, however, this approach would require either dispersive readout at very large qubit–cavity detuning or a substantially higher-frequency superconducting qubit, both of which remain active areas of research. Extending one or more of these calibration techniques to W-band frequencies will therefore be an important step toward determining the intrinsic added noise of the NKIPA.

\section{Conclusion}

In conclusion, we have demonstrated a resonant nanowire kinetic-inductance parametric amplifier operating in the W-band near $91~\mathrm{GHz}$ at a device temperature of $1.2~\mathrm{K}$. The amplifier is based on a lumped-element NbTiN resonator coupled to a WR-10 waveguide through a tapered slotline transition. From the power-dependent resonance shift, we extract a Kerr nonlinearity of $K/2\pi\approx -2\mathrm{kHz/photon}$, demonstrating a sufficiently strong kinetic-inductance nonlinearity to enable parametric amplification at mm-wave frequencies.

Using a symmetric two-pump four-wave-mixing scheme, we observe phase-insensitive gain approaching $18~\mathrm{dB}$, with the measured gain profiles in good agreement with a linearized Kerr-resonator model. The amplifier exhibits a $1$-dB compression power of approximately $-77\pm3~\mathrm{dBm}$ at the device input. When operated at the center frequency of the two pumps, the NKIPA enters the degenerate regime and exhibits the characteristic phase-dependent amplification and deamplification expected from coherent interference between the signal and idler fields.

These results demonstrate that kinetic-inductance nonlinearity can provide appreciable parametric gain and phase-sensitive operation well into the mm-wave regime, without relying on Josephson junctions. The combination of W-band operation, operation above $1~\mathrm{K}$, a simple resonant architecture, and appreciable power handling makes the NKIPA a promising platform for extending superconducting parametric amplifiers toward higher frequencies. Further optimization of the resonator coupling, nonlinearity, and pump configuration should enable increased gain and bandwidth and provide a path toward practical low-noise amplification for mm-wave quantum measurements, including high-frequency superconducting-qubit readout, quantum interconnect via mm-wave, and dark-matter detection.

\begin{acknowledgments}
This work is supported by the Department of Energy, Office of Basic Energy Sciences and Office of High Energy and Nuclear Physics, under contract DE-AC02-76SF00515. This material is based upon work supported by the U.S. Department of Energy Office of Science National Quantum Information Science Research Centers as part of the Q-NEXT center. Kevin Multani gratefully acknowledges support from the Natural Sciences and Engineering Research Council of Canada (NSERC). Part of this work was performed at the Stanford Nano Shared Facilities (SNSF) and Stanford Nanofabrication Facility (SNF), supported by the National Science Foundation under award ECCS-2026822. 
\end{acknowledgments}

\appendix

\section*{Appendix}

\section{Experimental setup}
\label{app:setup}
The package is mounted on the mixing-chamber stage of a BlueFors LD400 dilution refrigerator. During the measurements, the mixing-chamber heater is used to raise and stabilize the device temperature above \(1~\mathrm{K}\).

\begin{figure*}[t]
    \centering

    \begin{minipage}[t]{0.7\textwidth}
        \vspace{0pt}
        \centering
        \includegraphics[
            height=0.72\textheight,
            width=\linewidth,
            keepaspectratio
        ]{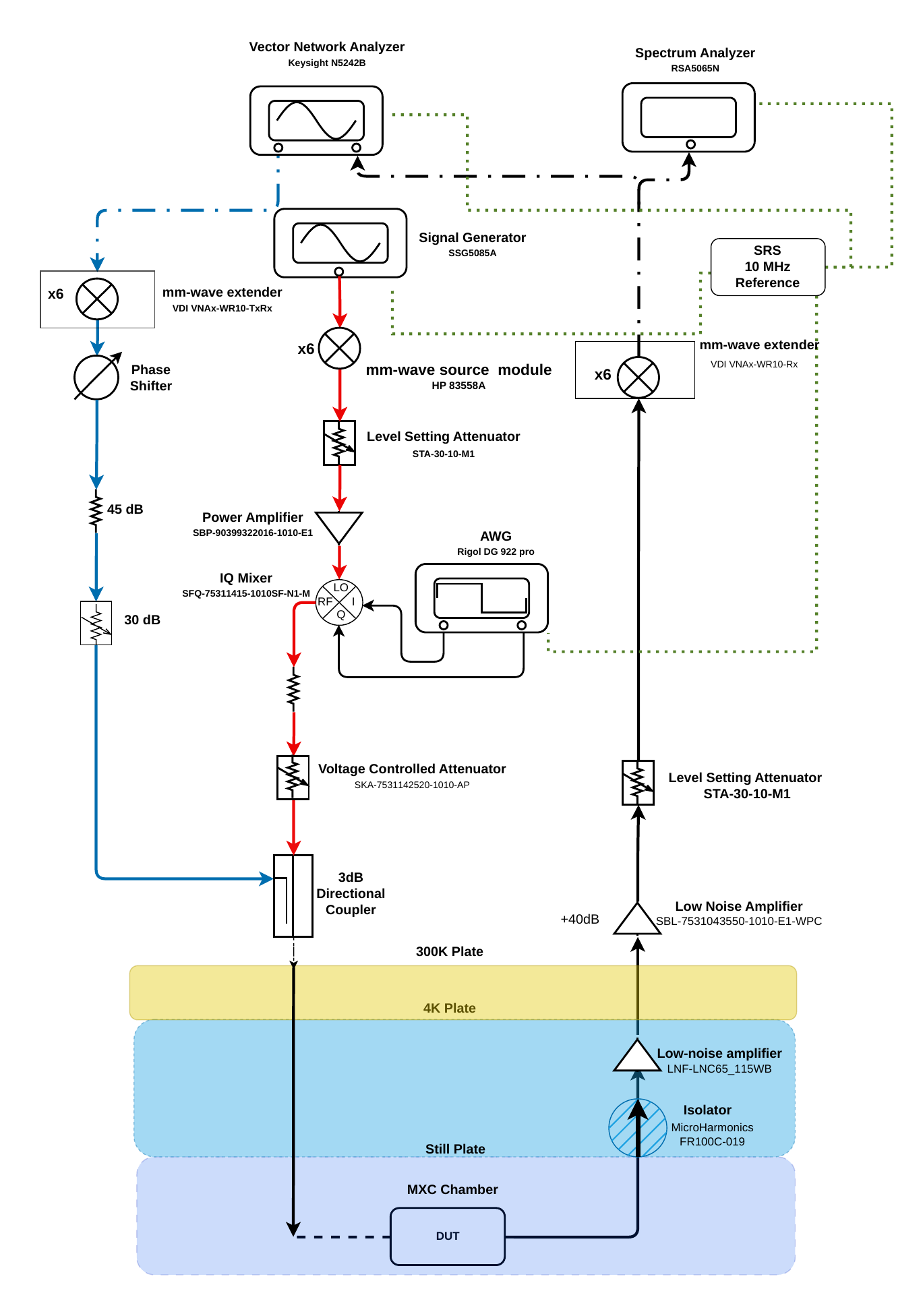}
    \end{minipage}
    \hfill
    \begin{minipage}[t]{0.25\textwidth}
        \vspace{0pt}
        \caption{\textbf{Millimeter-wave measurement setup.}
        Experimental configuration used for the single-tone and two-pump
measurements. The blue path is used for the single-tone VNA
measurement. In this configuration, the red pump-generation path is
disabled. For the two-pump measurement, the red path generates the
symmetric pump pair using the mm-wave source and IQ mixer,
while the VNA supplies the weak probe. The pump and probe signals are
combined before entering the cryogenic input line. The transmitted
signal is amplified and down-converted before detection at room
temperature.}
        \label{fig:measurement_setup}
    \end{minipage}

\end{figure*}

We perform two types of measurements, both shown schematically in Fig.~\ref{fig:measurement_setup}: the single-tone measurement discussed in Sec.~\ref{subsec:Resonator Characterization} and a two-pump measurement. For the single-tone mm-wave measurement, a Keysight N5242B vector network analyzer (VNA) drives a VDI VNAx-WR10-TxRx frequency-extension system with a multiplication factor of six. The extension system consists of a transceiver module (module 1) and a receiver module (module 2), which provide up- and down-conversion between microwave and mm-wave frequencies, thereby enabling measurements of \(S_{11}\) and \(S_{21}\). The generated mm-wave signal passes through \(45~\mathrm{dB}\) of fixed attenuation and a \(30~\mathrm{dB}\) level-setting attenuator before entering the cryostat.

Inside the dilution refrigerator, the signal is carried to the mixing-chamber stage through stainless-steel waveguide and coupled to the device using back-to-back waveguide-to-coaxial adapters. The cables and waveguide-to-coaxial transitions have a combined frequency-dependent insertion loss of approximately \(25\)--\(30~\mathrm{dB}\) across the W-band. The room-temperature attenuation and incident power at the device are calibrated using a power meter and independently referenced using the VNAxRx receiver. Nevertheless, cryogenic changes in the transmission of the signal path, together with small variations in waveguide alignment during thermal cycling, can introduce additional uncertainty in the power delivered to the device.

For the two-pump tone measurement, an independent, phase- and amplitude-controlled excitation is generated using an SSG5085A signal generator and an HP 83558A \(\times 6\) mm-wave source module. The output of the source module serves as the local oscillator (LO) for an SFQ-75311415-1010SF-N1-M IQ mixer. The in-phase and quadrature ports of the mixer are driven by a Rigol DG922 Pro arbitrary waveform generator, producing two pump tones symmetrically detuned from the LO frequency. The pump detuning is determined by the modulation frequency generated by the arbitrary waveform generator. The two pump tones are combined with the VNA probe tone using a \(3~\mathrm{dB}\) directional coupler. The combined signal is then routed through the \(300~\mathrm{K}\), \(4~\mathrm{K}\), and still stages to the device under test at the mixing-chamber stage.

The signal transmitted through the device is routed through the cryogenic output chain. A Micro Harmonics FR100C-019 isolator suppresses reflections and protects the device from amplifier back-action. The signal is subsequently amplified by an LNF-LNC65\_115WB cryogenic low-noise amplifier. At room temperature, an SBL-7531043550-1010-E1-WPC low-noise amplifier provides an additional gain of approximately \(40~\mathrm{dB}\). The amplified signal passes through a second STA-30-10-M1 level-setting attenuator and is down-converted using a VDI VNAx-WR10-Rx receiver extender. Depending on the measurement configuration, the down-converted signal is acquired using either the VNA or an RSA5065N spectrum analyzer. A common SRS \(10~\mathrm{MHz}\) reference is distributed among the room-temperature sources and analyzers to maintain frequency synchronization throughout the measurement.

\section{Input-Output Theory for a NKIPA}
\label{app:nkipa_gain_model}

We model the nanowire kinetic-inductance parametric amplifier as a
single resonant mode with a Kerr nonlinearity arising from the
current-dependent kinetic inductance. Following
Ref.~\cite{Xu2023MagneticField}, we write the nonlinear interaction
Hamiltonian as
\begin{equation}
\frac{H_{\mathrm{int}}}{\hbar}
=
-\frac{1}{4\hbar}
\frac{L_{k0}}{I_*^2}
I_{\mathrm{zpf}}^4
\left(a+a^\dagger\right)^4 ,
\label{eq:ki_quartic_hamiltonian}
\end{equation}
where \(L_{k0}\) is the linear kinetic inductance, \(I_*\) sets the
current scale of the nonlinearity, and \(I_{\mathrm{zpf}}\) is the
zero-point current of the resonator mode. We define the Kerr
coefficient as
\begin{equation}
K
=
-\frac{6L_{k0}}{\hbar I_*^2}
I_{\mathrm{zpf}}^4 ,
\label{eq:K_definition}
\end{equation}
so that \(K<0\) for the kinetic-inductance nonlinearity in our
convention. Using this definition, we can write
Eq.~\eqref{eq:ki_quartic_hamiltonian} as
\begin{equation}
\frac{H_{\mathrm{int}}}{\hbar}
=
\frac{K}{24}
\left(a+a^\dagger\right)^4 .
\end{equation}
Under the rotating-wave approximation, we retain only the
number-conserving terms,
\begin{equation}
\left(a+a^\dagger\right)^4
\rightarrow
6a^{\dagger 2}a^2
+
12a^\dagger a
+
3,
\end{equation}
which gives
\begin{equation}
\frac{H_{\mathrm{int}}}{\hbar}
=
\frac{K}{4}a^{\dagger 2}a^2
+
\frac{K}{2}a^\dagger a
+
\frac{K}{8}.
\end{equation}

Adding the linear resonator Hamiltonian
\(H_0/\hbar=\omega_0 a^\dagger a\), we obtain
\begin{equation}
\frac{H}{\hbar}
=
\left(\omega_0+\frac{K}{2}\right)a^\dagger a
+
\frac{K}{4}a^{\dagger 2}a^2
+
\frac{K}{8}.
\end{equation}
We absorb the photon-number-independent shift \(K/2\) into the
low-power resonance frequency,
\begin{equation}
\omega_r\equiv\omega_0+\frac{K}{2},
\end{equation}
and drop the constant energy offset \(K/8\). The effective resonator
Hamiltonian then becomes
\begin{equation}
\frac{H}{\hbar}
=
\omega_r a^\dagger a
+
\frac{K}{4}a^{\dagger 2}a^2 .
\label{eq:kerr_hamiltonian_appendix}
\end{equation}
We drive the resonator with two coherent pump tones at frequencies
\(\omega_{p1}\) and \(\omega_{p2}\), and define their center frequency
and pump detuning as
\begin{equation}
\Omega_0
=
\frac{\omega_{p1}+\omega_{p2}}{2},
\qquad
\Delta
=
\frac{\omega_{p2}-\omega_{p1}}{2}.
\label{eq:pump_center_detuning}
\end{equation}
We write the coherent intracavity pump field in the laboratory frame as
\begin{equation}
\alpha_{\mathrm{lab}}(t)
=
B e^{-i\omega_{p1}t}
+
C e^{-i\omega_{p2}t},
\label{eq:two_pump_lab}
\end{equation}
where \(B\) and \(C\) are the complex intracavity pump amplitudes. The corresponding intracavity pump photon numbers are \(n_1=|B|^2\) and \(n_2=|C|^2\).In the frame rotating at \(\Omega_0\), the coherent pump field becomes
\begin{equation}
\alpha(t)
=
B e^{-i\Delta t}
+
C e^{i\Delta t}.
\label{eq:two_pump_rotating}
\end{equation}

Because the pump fields themselves experience the Kerr nonlinearity,
we determine their intracavity populations self-consistently. We define
the total resonator linewidth as
\begin{equation}
\kappa=\kappa_c+\kappa_i,
\label{eq:kappa_total}
\end{equation}
where \(\kappa_c\) is the total external coupling rate and
\(\kappa_i\) is the internal loss rate. For the side-coupled geometry,
a field incident from one propagation direction couples to the
resonator at rate \(\kappa_c/2\). We denote the coherent input amplitudes of the two pumps by
\(s_{{\rm in},1}\) and \(s_{{\rm in},2}\), with the normalization

\begin{equation}
|s_{{\rm in},j}|^2
=
\frac{P_j}{\hbar\omega_{pj}},
\qquad j=1,2,
\label{eq:input_pump_power}
\end{equation}

where \(P_j\) is the corresponding pump power at the device plane.
Taking the classical expectation value of the Heisenberg--Langevin
equation associated with Eq.~\eqref{eq:kerr_hamiltonian_appendix}
gives

\begin{equation}
\begin{aligned}
\dot{\alpha}_{\mathrm{lab}}
={}&
-\left(
i\omega_r+\frac{\kappa}{2}
\right)\alpha_{\mathrm{lab}}
-i\frac{K}{2}
|\alpha_{\mathrm{lab}}|^2\alpha_{\mathrm{lab}}
\\
&+
\sqrt{\frac{\kappa_c}{2}}\,
s_{{\rm in},1}e^{-i\omega_{p1}t}
+
\sqrt{\frac{\kappa_c}{2}}\,
s_{{\rm in},2}e^{-i\omega_{p2}t}.
\end{aligned}
\label{eq:classical_pump_eom}
\end{equation}

Substituting Eq.~\eqref{eq:two_pump_lab} into the nonlinear term gives
components at the two applied pump frequencies,
\begin{align}
\left(
|\alpha_{\mathrm{lab}}|^2\alpha_{\mathrm{lab}}
\right)_{\omega_{p1}}
&=
(n_1+2n_2)
B e^{-i\omega_{p1}t},
\\
\left(
|\alpha_{\mathrm{lab}}|^2\alpha_{\mathrm{lab}}
\right)_{\omega_{p2}}
&=
(2n_1+n_2)
C e^{-i\omega_{p2}t}.
\end{align}
The factor of two multiplying the occupation of the opposite pump
arises from cross-phase modulation. The nonlinear term also generates
components at \(2\omega_{p1}-\omega_{p2}\) and
\(2\omega_{p2}-\omega_{p1}\); we neglect these off-resonant sidebands
when determining the steady-state amplitudes of the applied pumps.

We now equate the terms oscillating at \(\omega_{p1}\) and
\(\omega_{p2}\) in Eq.~\eqref{eq:classical_pump_eom}. For pump 1, we
obtain

\begin{equation}
\left[
\frac{\kappa}{2}
+
i\left(
\omega_r-\omega_{p1}
+\frac{K}{2}(n_1+2n_2)
\right)
\right]B
=
\sqrt{\frac{\kappa_c}{2}}\,
s_{{\rm in},1},
\label{eq:pump1_amplitude}
\end{equation}

while pump 2 obeys

\begin{equation}
\left[
\frac{\kappa}{2}
+
i\left(
\omega_r-\omega_{p2}
+\frac{K}{2}(2n_1+n_2)
\right)
\right]C
=
\sqrt{\frac{\kappa_c}{2}}\,
s_{{\rm in},2}.
\label{eq:pump2_amplitude}
\end{equation}

Taking the modulus squared of
Eqs.~\eqref{eq:pump1_amplitude} and
\eqref{eq:pump2_amplitude}, and using
Eq.~\eqref{eq:input_pump_power}, gives the coupled self-consistent
photon-number equations
\begin{align}
n_1 &=
\frac{
(\kappa_c/2)P_1/(\hbar\omega_{p1})
}{
(\kappa/2)^2
+
\left[
\omega_r-\omega_{p1}
+\frac{K}{2}(n_1+2n_2)
\right]^2
},
\label{eq:n1_self_consistent}
\\
n_2 &=
\frac{
(\kappa_c/2)P_2/(\hbar\omega_{p2})
}{
(\kappa/2)^2
+
\left[
\omega_r-\omega_{p2}
+\frac{K}{2}(2n_1+n_2)
\right]^2
}.
\label{eq:n2_self_consistent}
\end{align}

We solve Eqs.~\eqref{eq:n1_self_consistent} and
\eqref{eq:n2_self_consistent} simultaneously to determine the nonlinear
pumped steady state. In the weak-drive limit, the Kerr-induced
frequency shifts become negligible and these equations reduce to the
usual Lorentzian intracavity photon-number expressions.

We next consider small fluctuations about the coherent pumped state.
In the frame rotating at \(\Omega_0\), we write
\begin{equation}
a(t)
=
\alpha(t)
+
\delta a(t),
\label{eq:field_linearization}
\end{equation}
where \(\alpha(t)\) is the coherent two-pump field defined in
Eq.~\eqref{eq:two_pump_rotating}. We expand the Kerr interaction to
second order in \(\delta a\) and retain only the slowly rotating terms.
This procedure gives the linearized Hamiltonian
\begin{equation}
\frac{H_{\mathrm{lin}}}{\hbar}
=
\Delta_c\,\delta a^\dagger\delta a
+
\frac{\epsilon}{2}\delta a^{\dagger 2}
+
\frac{\epsilon^*}{2}\delta a^2 ,
\label{eq:linearized_hamiltonian}
\end{equation}
where
\begin{equation}
\Delta_c
=
\omega_c-\Omega_0,
\qquad
\omega_c
=
\omega_r+K(n_1+n_2),
\label{eq:Delta_c_def}
\end{equation}
and
\begin{equation}
\epsilon
=
KBC
=
K\sqrt{n_1n_2}\,
e^{i(\phi_1+\phi_2)} .
\label{eq:epsilon_def}
\end{equation}
The term \(K(n_1+n_2)\) gives the pump-induced shift of the
small-signal resonance, while \(\epsilon\) describes the effective
four-wave-mixing interaction between fluctuations symmetric about
\(\Omega_0\).

For the hanger geometry, the fluctuation field obeys
\begin{equation}
\dot{\delta a}
=
-\left(
\frac{\kappa}{2}
+i\Delta_c
\right)\delta a
-i\epsilon\,\delta a^\dagger
+
\sqrt{\frac{\kappa_c}{2}}\,a_{{\rm in},L}
+
\sqrt{\frac{\kappa_c}{2}}\,a_{{\rm in},R}
+
\sqrt{\kappa_i}\,a_{{\rm in},i}.
\label{eq:fluctuation_langevin}
\end{equation}

We combine this equation with its Hermitian conjugate and write
\begin{equation}
\frac{d}{dt}
\begin{pmatrix}
\delta a\\
\delta a^\dagger
\end{pmatrix}
=
\mathbf{M}
\begin{pmatrix}
\delta a\\
\delta a^\dagger
\end{pmatrix}
+
\sqrt{\frac{\kappa_c}{2}}
\begin{pmatrix}
a_{{\rm in},L}+a_{{\rm in},R}\\
a_{{\rm in},L}^\dagger+a_{{\rm in},R}^\dagger
\end{pmatrix}
+
\sqrt{\kappa_i}
\begin{pmatrix}
a_{{\rm in},i}\\
a_{{\rm in},i}^\dagger
\end{pmatrix},
\label{eq:matrix_langevin}
\end{equation}
where
\begin{equation}
\mathbf{M}
=
\begin{pmatrix}
-\kappa/2-i\Delta_c & -i\epsilon\\
+i\epsilon^* & -\kappa/2+i\Delta_c
\end{pmatrix}.
\label{eq:M_matrix}
\end{equation}

We introduce the probe detuning $\nu=\omega-\Omega_0$.
Taking the Fourier transform gives
\begin{equation}
\begin{aligned}
-i\nu
\begin{pmatrix}
\overline{\delta a}[\nu]\\
\overline{\delta a}^{\dagger}[-\nu]
\end{pmatrix}
={}&
\mathbf M
\begin{pmatrix}
\overline{\delta a}[\nu]\\
\overline{\delta a}^{\dagger}[-\nu]
\end{pmatrix}\\
&+\sqrt{\frac{\kappa_c}{2}}
\begin{pmatrix}
\overline a_{\mathrm{in},L}[\nu]
+\overline a_{\mathrm{in},R}[\nu]\\
\overline a_{\mathrm{in},L}^{\dagger}[-\nu]
+\overline a_{\mathrm{in},R}^{\dagger}[-\nu]
\end{pmatrix}\\
&+\sqrt{\kappa_i}
\begin{pmatrix}
\overline a_{\mathrm{in},i}[\nu]\\
\overline a_{\mathrm{in},i}^{\dagger}[-\nu]
\end{pmatrix},
\end{aligned}
\label{eq:fourier_langevin}
\end{equation}
where $\mathbf M$ is defined in Eq.~\eqref{eq:M_matrix}.
Solving,
\begin{equation}
\begin{aligned}
\begin{pmatrix}
\overline{\delta a}[\nu]\\
\overline{\delta a}^{\dagger}[-\nu]
\end{pmatrix}
={}&-(\mathbf M+i\nu\mathbf 1)^{-1}\\
&\times\Biggl[
\sqrt{\frac{\kappa_c}{2}}
\begin{pmatrix}
\overline a_{\mathrm{in},L}[\nu]
+\overline a_{\mathrm{in},R}[\nu]\\
\overline a_{\mathrm{in},L}^{\dagger}[-\nu]
+\overline a_{\mathrm{in},R}^{\dagger}[-\nu]
\end{pmatrix}\\
&\qquad+\sqrt{\kappa_i}
\begin{pmatrix}
\overline a_{\mathrm{in},i}[\nu]\\
\overline a_{\mathrm{in},i}^{\dagger}[-\nu]
\end{pmatrix}
\Biggr].
\end{aligned}
\label{eq:fluctuation_solution}
\end{equation}

and the intracavity field becomes
\begin{equation}
\begin{aligned}
\overline{\delta a}[\nu]
={}&\frac{\sqrt{\kappa_c/2}}{D(\nu)}
\Biggl\{
\left[\frac{\kappa}{2}-i(\Delta_c+\nu)\right]\\
&\quad\times
\left(\overline a_{\mathrm{in},L}[\nu]
+\overline a_{\mathrm{in},R}[\nu]\right)\\
&\quad-i\epsilon
\left(\overline a_{\mathrm{in},L}^{\dagger}[-\nu]
+\overline a_{\mathrm{in},R}^{\dagger}[-\nu]\right)
\Biggr\}\\
&+\frac{\sqrt{\kappa_i}}{D(\nu)}
\Biggl\{
\left[\frac{\kappa}{2}-i(\Delta_c+\nu)\right]
\overline a_{\mathrm{in},i}[\nu]\\
&\qquad-i\epsilon\,
\overline a_{\mathrm{in},i}^{\dagger}[-\nu]
\Biggr\},
\end{aligned}
\label{eq:intracavity_field}
\end{equation}
where $\kappa=\kappa_c+\kappa_i$ and
\begin{equation}
D(\nu)
=\Delta_c^2+\frac{\kappa^2}{4}
-\nu^2-|\epsilon|^2-i\kappa\nu.
\label{eq:D_nu}
\end{equation}

Using the input--output relation for the hanger geometry\cite{Ganjam2024},
\begin{equation*}
\overline a_{\mathrm{out},R}[\nu]
=
\overline a_{\mathrm{in},L}[\nu]
-\sqrt{\frac{\kappa_c}{2}}\,
\overline{\delta a}[\nu],
\end{equation*}
and substituting Eq.~\eqref{eq:intracavity_field},
the transmitted right-moving field becomes
\begin{equation}
\begin{aligned}
\overline a_{\mathrm{out},R}[\nu]
={}&g_s\,\overline a_{\mathrm{in},L}[\nu]
+g_i\,\overline a_{\mathrm{in},L}^{\dagger}[-\nu]\\
&+(g_s-1)\overline a_{\mathrm{in},R}[\nu]
+g_i\,\overline a_{\mathrm{in},R}^{\dagger}[-\nu]\\
&+\sqrt{\frac{2\kappa_i}{\kappa_c}}\,
(g_s-1)\overline a_{\mathrm{in},i}[\nu]\\
&+\sqrt{\frac{2\kappa_i}{\kappa_c}}\,
g_i\,\overline a_{\mathrm{in},i}^{\dagger}[-\nu],
\end{aligned}
\label{eq:quantum_transmitted_field}
\end{equation}
where $g_s\equiv g_s(\nu)$ and $g_i\equiv g_i(\nu)$
are the signal and idler amplitudes,
\begin{align}
g_s(\nu)
&=
1-\frac{\kappa_c}{2}
\frac{\kappa/2-i(\Delta_c+\nu)}{D(\nu)},
\label{eq:gs_appendix}\\
g_i(\nu)
&=
\frac{i\epsilon\kappa_c}{2D(\nu)}.
\label{eq:gi_appendix}
\end{align}

With a coherent probe applied only at the signal frequency and no coherent idler input, the signal power gain is
\begin{equation}
G(\nu)=\left|g_s(\nu)\right|^2 .
\end{equation}

Finally, when we turn off the parametric interaction
\((\epsilon=0)\), Eqs.~\eqref{eq:D_nu} and
\eqref{eq:gs_appendix} reduce to the standard notch-resonator
transmission,
\begin{equation}
S_{21}(\nu)
=
1
-
\frac{\kappa_c/2}
{\kappa/2+i(\Delta_c-\nu)} .
\label{eq:notch_response_appendix}
\end{equation}

The nonlinear transmission response used to characterize the Kerr
nonlinearity in Sec.~III\,A follows from the single-tone limit of the
two-pump equations above. We drive the resonator at frequency
\(\omega_d\) from one propagation direction and set \(n_2=0\). We write
the coherent intracavity field as
\begin{equation}
\alpha_{\rm lab}(t)=\alpha e^{-i\omega_d t},
\qquad
n_{\rm ph}=|\alpha|^2,
\end{equation}
and denote the coherent input amplitude by \(s_{\rm in}\). Taking single-tone limit of Eq.~\eqref{eq:n1_self_consistent}, the steady state photon intracavity amplitude is consequently 

\begin{equation}
\alpha
=
\frac{
\sqrt{\kappa_c/2}\,s_{\rm in}
}{
\kappa/2+i\Delta_{\rm eff}
}.
\label{eq:single_tone_alpha}
\end{equation}

where $
\Delta_{\rm eff}
=
\omega_r-\omega_d+(K/2)n_{\rm ph},
$ and $|s_{\rm in}|^2=P_{\rm in}/(\hbar\omega_d)$. Now using the input--output relation for the transmitted field,
\begin{equation}
s_{\rm out,R}
=
s_{\rm in}
-
\sqrt{\frac{\kappa_c}{2}}\,\alpha,
\end{equation}
gives the ideal nonlinear transmission coefficient
\begin{equation}
S_{21}
=
\frac{s_{\rm out,R}}{s_{\rm in}}
=
1-
\frac{\kappa_c/2}{
\kappa/2+
i\left(
\omega_r-\omega_d+\frac{K}{2}n_{\rm ph}
\right)
}.
\label{eq:single_tone_s21_dimensional}
\end{equation}

To recover the normalized form used in the main text, we define the
resonant linear-cavity photon-number scale
\begin{equation}
|\tilde{s}_{\rm in}|^2
\equiv
\frac{2\kappa_c}{\kappa^2}|s_{\rm in}|^2
=
\frac{2\kappa_c}{\kappa^2}
\frac{P_{\rm in}}{\hbar\omega_d},
\end{equation}
together with
\begin{equation}
\delta
\equiv
\frac{\omega_r-\omega_d}{\kappa},
\qquad
\xi
\equiv
-\frac{K|\tilde{s}_{\rm in}|^2}{2\kappa},
\qquad
n
\equiv
\frac{n_{\rm ph}}{|\tilde{s}_{\rm in}|^2}.
\label{eq:normalized_kerr_variables}
\end{equation}
These definitions give
\begin{equation}
\delta-\xi n
=
\frac{\Delta_{\rm eff}}{\kappa}.
\end{equation}
Substituting Eq.~(B38) into $n_{\rm ph}=|\alpha|^2$ and using these definitions, the normalized intracavity occupation satisfies the self-consistency condition
\begin{equation}
n
=
\frac{1}{1+4(\delta-\xi n)^2},
\label{eq:kerr_selfconsistent}
\end{equation}
which has three real solutions over a finite range of $\delta$ when $\xi>4/\sqrt{27}$. The transmission then follows as
\begin{equation}
S_{21}
=
1-
\frac{\kappa_c}{\kappa}
\frac{1}{
1+2i(\delta-\xi n)
}.
\end{equation}

\begin{figure*}[t]
    \centering
    \includegraphics[width=\textwidth]{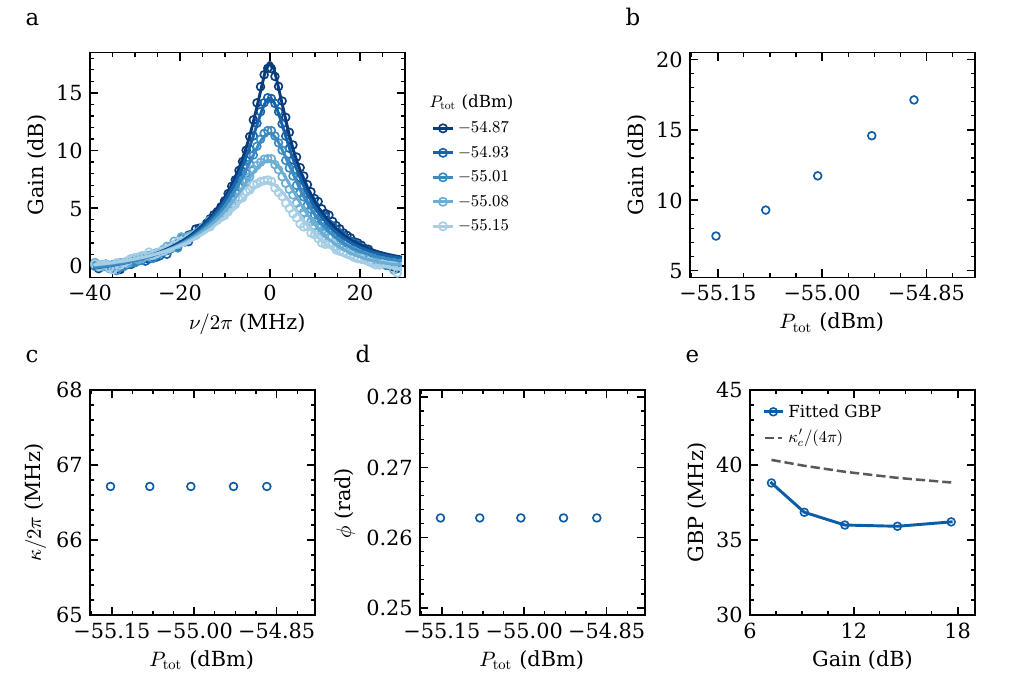}
    \caption{
    Two-pump phase-insensitive amplification at $1.2\,\mathrm{K}$.
    (a) Measured gain spectra (open circles) and model fits
    (solid curves) for five pump settings.
    (b) Measured gain versus inferred total pump power
    $P_{\mathrm{tot}}$.
    (c) Loaded linewidth $\kappa/2\pi$ and
    (d) shared fitted asymmetry phase $\phi$ versus $P_{\mathrm{tot}}$.
    (e) Gain--bandwidth product extracted from the
fitted spectra versus fitted gain. The dashed curve shows
the high-gain reference $\kappa_c^{\prime}/(4\pi)$ from
Eq.~\eqref{eq:GBP}, evaluated using the fitted effective
cavity detuning of each spectrum.
    }
    \label{fig:two_pump_gain}
\end{figure*}

Finally, we account phenomenologically for a small complex rotation of
the resonator circle caused by impedance mismatch in the feedline and
measurement chain through the factor \(e^{i\phi}/\cos\phi\). The
nonlinear hanger response then becomes
\begin{equation}
S_{21}
=
1-
\frac{\kappa_c}{\kappa_c+\kappa_i}
\frac{e^{i\phi}}{\cos\phi}
\frac{1}{
1+2i(\delta-\xi n)
},
\label{eq:nonlinear_hanger_response}
\end{equation}
which gives Eq.~(3) of the main text.

\section{Gain Feature Fits}
\label{app:gain_fits}
We fit the phase-insensitive gain spectra using the complex
signal response
\begin{equation}
g_s(\nu)
=
1-
e^{i\phi}\frac{\kappa_c}{2}
\frac{
\frac{\kappa}{2}-i(\Delta_c+\nu)
}{
\left(\frac{\kappa}{2}\right)^2
+\Delta_c^2-\nu^2-|\epsilon|^2-i\kappa\nu
},
\label{eq:gain_feature_fit}
\end{equation}
with power gain $G=|g_s|^2$. The phase factor $e^{i\phi}$
accounts for line-shape asymmetries arising from impedance
mismatches and reflections in the coupling
network~\cite{parker2022degenerate}. The five spectra are
fitted jointly with a shared asymmetry phase. The low power resonance frequency and quality factors are fixed
at $\omega_r/2\pi=91.039\,\mathrm{GHz}$,
$Q_i=5.4\times10^4$, and $Q_c=1400$, using the values
obtained from single-tone spectroscopy. This resonance
frequency is approximately $170\,\mathrm{MHz}$ lower than
that in Fig.~2 because the resonance redshifted during a
subsequent cooldown cycle. In the overcoupled regime,
$Q_i$ has minimal effect on the NKIPA
gain~\cite{parker2022degenerate}.

The on-chip pump powers are not precisely known because
the pump-path attenuation is uncertain. Room-temperature
source powers and estimated path losses provide initial
estimates. Comparing the detected pump tones with the more
accurately calibrated probe tone gives a power separation
of approximately $35\,\mathrm{dB}$, providing an experimental
consistency check on these estimates.

To infer the on-chip pump powers, we solve for the
self-consistent intracavity pump populations and fit the
gain response. We fix $K/2\pi=-2.0\,\mathrm{kHz/photon}$
and use the experimental pump detuning of
$\Delta/2\pi=130\,\mathrm{MHz}$. The model uses a common
power imbalance between the two pump tones for all five
spectra. The total pump power is $P_{\mathrm{tot}}=P_1+P_2$,
with the powers summed in linear units.

Figure~\ref{fig:two_pump_gain}(a) shows the measured spectra
and fitted responses. The measured gain increases from
$7.45$ to $17.13\,\mathrm{dB}$ as the inferred total pump
power increases from $-55.15$ to $-54.87\,\mathrm{dBm}$
[Fig.~\ref{fig:two_pump_gain}(b)]. The fixed quality factors
give an external coupling linewidth of
$\kappa_c/2\pi=65.03\,\mathrm{MHz}$ and a loaded linewidth
of $\kappa/2\pi=66.71\,\mathrm{MHz}$
[Fig.~\ref{fig:two_pump_gain}(c)]. The shared fitted
asymmetry phase is $\phi=0.263\,\mathrm{rad}$
[Fig.~\ref{fig:two_pump_gain}(d)].

We define the gain--bandwidth product (GBP) as
\begin{equation}
\mathrm{GBP}=B_{3\mathrm{dB}}\sqrt{G_{\mathrm{pk}}},
\end{equation}
where $B_{3\mathrm{dB}}$ is the full bandwidth between the
peak-minus-$3\,\mathrm{dB}$ crossings and $G_{\mathrm{pk}}$
is the peak linear power gain.
Figure~\ref{fig:two_pump_gain}(e) shows the GBP extracted
from the fitted spectra as a function of fitted gain.
The fitted GBP ranges from $36$ to $39\,\mathrm{MHz}$, with a mean of $37\,\mathrm{MHz}$.
For a symmetrically coupled hanger, the high-gain limit
of Eq.~\eqref{eq:gain_feature_fit} gives
\begin{equation}
\mathrm{GBP}
\simeq
\frac{\kappa_c}{4\pi}
\sqrt{1+\left(\frac{2\Delta_c}{\kappa}\right)^2}
=
\frac{\kappa_c^{\prime}}{4\pi}.
\label{eq:GBP}
\end{equation}
Here, $\kappa_c$ is the total external coupling rate into
both feedline directions. The fitted effective cavity
detunings range from $\Delta_c/(2\pi)=21.8$ to
$24.5\,\mathrm{MHz}$. The dashed curve in
Fig.~\ref{fig:two_pump_gain}(e) shows
$\kappa_c^{\prime}/(4\pi)$ evaluated separately for each
fitted detuning. The model derived from the NKIPA Hamiltonian reproduces the
measured gain spectra and their evolution with pump power.

\section{Phase-Sensitive Gain and Time-Domain Fitting}
\label{app:phase_sensitive_fit}

At the degenerate operating point, the signal and idler occupy the
same frequency, $\omega_s=\omega_i=\Omega_0$, where
$\Omega_0=(\omega_{p1}+\omega_{p2})/2$, and therefore interfere coherently at the output. At $\nu=0$, Eq.~\eqref{eq:quantum_transmitted_field} gives, for a coherent probe incident from the left and with
$\langle a_{\mathrm{in},R}\rangle=\langle a_{\mathrm{in},i}\rangle=0$,
\begin{equation}
\langle a_{\mathrm{out},R}\rangle
= g_s(0)\,\langle a_{\mathrm{in},L}\rangle
+ g_i(0)\,\langle a_{\mathrm{in},L}^{\dagger}\rangle .
\label{eq:D1}
\end{equation}

For a coherent input signal with $\langle a_{\mathrm{in},L}\rangle
=|\alpha_s|e^{i\varphi_s}$, the coherent output amplitude becomes
\begin{equation}
\alpha_{\mathrm{out}}
=
|\alpha_s|
\left[
g_s e^{i\varphi_s}
+
g_i e^{-i\varphi_s}
\right],
\label{eq:psa_coherent_output}
\end{equation}
where $g_s\equiv g_s(0)$ and $g_i\equiv g_i(0)$. Because the idler
carries the conjugate of the probe phase, the corresponding power gain,
$G_{\mathrm{PSA}}=|\alpha_{\mathrm{out}}|^2/|\alpha_s|^2$, depends on
twice the signal phase,
\begin{equation}
G_{\mathrm{PSA}}
=
|g_s|^2+|g_i|^2
+
2|g_s||g_i|\cos(2\Phi),
\label{eq:psa_interference_gain}
\end{equation}
where $\Phi$ is the probe phase relative to the pump-defined reference,
$\varphi_s-(\varphi_{p1}+\varphi_{p2})/2$, measured from the point of
maximum gain. The location of this point depends on the phases of $g_s$ and $g_i$ and on
the propagation delays of the pump and probe lines, and is not needed in
what follows.

The maximum and minimum phase-sensitive gains are
$G_{\max}=(|g_s|+|g_i|)^2$ and
$G_{\min}=(|g_s|-|g_i|)^2$, so
Eq.~\eqref{eq:psa_interference_gain} can be written as
\begin{equation}
G_{\mathrm{PSA}}(\Phi)
=
G_{\max}\cos^2\Phi
+
G_{\min}\sin^2\Phi.
\label{eq:ideal_psa_gain}
\end{equation}

To vary the relative phase continuously, we hold the probe frequency
fixed and offset the center frequency of the two pump tones, so that
$\delta f=f_s-(f_{p1}+f_{p2})/2\neq0$. Because $|\delta f|\ll\kappa/2\pi$,
$g_s$ and $g_i$ remain at their $\nu=0$ values, and the idler, separated
from the probe by $2|\delta f|$, falls within the detection bandwidth. For a
constant offset, the
relative phase evolves as
\begin{equation}
\Phi_{\mathrm{id}}(t)
=
2\pi\delta f\,t+\Phi_0.
\label{eq:ideal_psa_phase}
\end{equation}
where $\Phi_0$ is the relative phase at the start of the record, $t=0$.
Because the gain depends on $\cos^2\Phi$, consecutive amplification
maxima are separated by $T_{\mathrm{PSA}}=1/(2|\delta f|)$; the offset of
$\delta f\approx25~\mathrm{mHz}$ used here therefore produces gain
oscillations with a period of approximately $20~\mathrm{s}$.

Although the pump and probe sources share a common $10~\mathrm{MHz}$ reference (Appendix~\ref{app:setup}), residual relative phase fluctuations remain between the two synthesis chains. The $\times6$ frequency multiplication amplifies the source phase noise, while temperature-dependent phase shifts in the separate signal paths can introduce additional slow drift. These effects cause small fluctuations in the instantaneous pump--probe frequency offset, leading to deviations from uniform phase accumulation. We therefore write the relative phase as
\begin{equation}
\Phi(t)
=
2\pi\delta f\,t+\Phi_0+\delta\Phi(t),
\label{eq:nonideal_psa_phase}
\end{equation}
where $\delta\Phi(t)$ describes the slowly varying phase deviation. Its
time derivative, $\dot{\delta\Phi}(t)/(2\pi)$, gives the deviation of
the instantaneous relative frequency offset from the nominal value
$\delta f$.

Because the local phase velocity,
$d\Phi/dt=2\pi\delta f+\dot{\delta\Phi}(t)$, drifts slowly, the gain
extrema are unevenly spaced and their apparent widths vary, while the
phase-sensitive gain relation itself is unchanged. In the fit, we require
$\dot{\delta\Phi}(t)$ to vary slowly compared with $T_{\mathrm{PSA}}$, so
that $\delta\Phi(t)$ cannot reshape individual oscillations.

We model the measured time-domain response by evaluating the ideal
phase-sensitive gain at this time-dependent phase,
\begin{equation}
G_{\mathrm{fit}}(t)
=
G_{\min}(t)
+
\left[
G_{\max}(t)-G_{\min}(t)
\right]
\cos^2\!\left[\Phi(t)\right].
\label{eq:psa_time_domain_fit}
\end{equation}
Here, $G_{\max}(t)$ and $G_{\min}(t)$ allow for slow variations in the
amplification and deamplification envelopes over the measurement
record; if these variations are negligible, they reduce to the constant
values $G_{\max}$ and $G_{\min}$ defined above. Figure~3(b) shows the
measured gain and Eq.~\eqref{eq:psa_time_domain_fit}, both normalized by
the phase-insensitive gain $G_{\mathrm{PI}}$ at the same pump settings.

\section{Temperature Dependence of Parametric Gain}
\label{app:temperature_gain}

\begin{figure}[t]
    \centering
    \includegraphics[width=\linewidth]{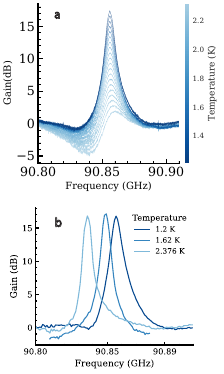}
\caption{
Temperature dependence of the NKIPA parametric gain.
(a) Measured gain spectra as the device temperature is increased while
the two pump frequencies are held fixed. The gain feature shifts in
frequency with the temperature-dependent resonator frequency, and the
peak gain decreases as the pump-defined center frequency moves away
from the optimal amplifier operating point.
(b) Representative gain traces at three temperatures after retuning the
two pump frequencies at each temperature to track the shifted nonlinear
operating point and recover the maximum gain.
}
    \label{fig:temperature_gain}
\end{figure}

We also characterize the parametric gain as a function of device
temperature. The temperature dependence of the superconducting kinetic
inductance shifts the resonator frequency, and therefore changes the
operating point of the parametric amplifier. Similar temperature-induced
frequency shifts have been observed in mm-wave
kinetic-inductance resonators and are associated with the temperature
dependence of the superconducting kinetic inductance
\cite{anferov2020millimeter}.

Figure~\ref{fig:temperature_gain}(a) shows the measured gain spectra as
the device temperature is increased while the two pump frequencies are
kept fixed. The gain feature shifts in frequency with temperature,
following the shift of the underlying resonator. At the same time, the
peak gain is progressively reduced because the fixed pump pair no
longer remains centered on the optimal nonlinear operating point.

This behavior is captured by the two-pump gain model derived in
Appendix~B. The pump pair defines the center frequency
$\Omega_0=(\omega_{p1}+\omega_{p2})/2$, while the relevant detuning for
the linearized amplifier response is
$\Delta_c=\omega_c-\Omega_0$, with
$\omega_c=\omega_r+K(n_1+n_2)$. As the device temperature changes, the
resonance frequency $\omega_r$ shifts through the temperature dependence
of the kinetic inductance. If the pump frequencies are held fixed,
$\Omega_0$ remains unchanged while $\omega_c$ moves, causing
$\Delta_c$ to depart from its optimal value and reducing the parametric
gain.

Figure~\ref{fig:temperature_gain}(b) shows representative gain
profiles at three selected temperatures after retuning the two pump
frequencies at each temperature. As the resonator frequency shifts with
temperature, the pump-defined center frequency $\Omega_0$ is adjusted
to follow the corresponding nonlinear operating point. This restores
the optimal effective detuning $\Delta_c$ and recovers the maximum
parametric gain. The persistence of comparable peak gain after
retuning shows that the reduction observed in Fig.~\ref{fig:temperature_gain}(a)
is primarily due to the temperature-induced shift of the amplifier
operating point rather than an intrinsic suppression of the
four-wave-mixing process.

\section{Single-Pump Parametric Amplification}
\label{app:single_pump}

In addition to the two-pump amplification scheme discussed in the
main text, we also operate the NKIPA using a conventional single-pump
four-wave-mixing configuration, similar to the measurements reported
in Refs.~\cite{anferov2020millimeter,PhysRevApplied.19.034024}. In this configuration, a
strong pump tone at frequency $\omega_p$ and a weak signal tone at
frequency $\omega_s$ are applied simultaneously to the resonator. The
signal is kept at a fixed detuning from the pump,
$\Delta_{\mathrm{sp}}=\omega_s-\omega_p$, while the pump and signal frequencies are
swept together across the nonlinear resonance.

\begin{figure}[t]
    \centering
    \includegraphics[width=\linewidth]{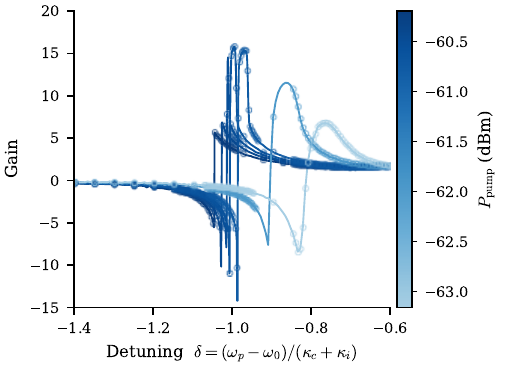}
    \caption{
    Single-pump parametric amplification of the NKIPA. Measured signal gain as a function of the normalized pump--resonator detuning $\delta$
   for different pump powers. As the pump power is increased, the resonator is driven further into the nonlinear regime and a pronounced gain feature develops near the onset of bifurcation. The measurement configuration and resulting gain behavior are analogous to the single-pump four-wave-mixing measurements reported in Refs.~\cite{anferov2020millimeter,PhysRevApplied.19.034024}.
    }
    \label{fig:single_pump}
\end{figure}

The amplification originates from the Kerr nonlinearity associated
with the current-dependent kinetic inductance. Under a sufficiently
strong pump drive, the four-wave-mixing interaction converts two pump
photons into a signal and an idler photon, satisfying
$2\omega_p=\omega_s+\omega_i$. The generated idler therefore appears
at $\omega_i=2\omega_p-\omega_s=\omega_p-\Delta_{\mathrm{sp}}$, so that the signal
and idler remain symmetrically detuned from the pump throughout the
frequency sweep. Parametric amplification is strongest when the pump, signal, and idler
all lie within the resonator bandwidth and the pump drives the
resonator close to the nonlinear bifurcation regime
\cite{anferov2020millimeter}. As the pump power increases, the kinetic-inductance
nonlinearity produces a power-dependent Kerr shift of the resonator,
causing the frequency region of maximum gain to move relative to the
low-power resonance. Near the bifurcation point, the nonlinear
susceptibility becomes large and the four-wave-mixing process produces
substantial signal gain.

To characterize this response, we sweep $\omega_p$ and $\omega_s$
simultaneously while maintaining a fixed $\Delta_{\mathrm{sp}}$ and repeat the
measurement for several pump powers. Figure~\ref{fig:single_pump}
shows the measured signal gain as a function of the normalized
pump--resonator detuning
$\delta=(\omega_p-\omega_0)/(\kappa_c+\kappa_i)$, where $\omega_0$ is
the low-power resonance frequency. At low pump powers, the response
remains close to zero gain. With increasing pump power, the resonance
is progressively shifted by the Kerr nonlinearity and a pronounced
parametric-gain feature develops. The gain increases as the operating
point approaches the bifurcation regime, qualitatively reproducing the
single-pump four-wave-mixing behavior reported previously in
Refs.~\cite{anferov2020millimeter,PhysRevApplied.19.034024}.

\bibliography{2026-05-29-prapplied-references}

\end{document}